# Large-Scale Adoption of Robot Tutors in Classrooms

Aditi Ramachandran, Laura Boccanfuso
Van Robotics, Inc.

## ABSTRACT

Social robot tutors have not yet been widely adopted by schools. It is clear that more research must be conducted to investigate the complex process of adoption of educational robots by school systems and to inform understanding of how robot tutors can be utilized during regular classroom activity. To explore the process by which robots are adopted by schools and the factors that contribute to their successful long-term use in the classroom, we formulated an adoption methodology and conducted a large-scale deployment of social robot tutors in schools. In this paper, we present the results of a 3-Phase approach for promoting the large-scale adoption of robot tutors into schools. In Phase 1, we evaluate the effectiveness of outreach, placement and basic training efforts for placing robots in a large number of schools. In Phase 2, we investigate the level of successful classroom integration based on the completion of, and adherence to, an unsupervised study protocol with classroom robots. In Phase 3, we provide school-specific recommendations to support long-term adoption and report on school plans for continuing use of the robot tutors. Using this methodology, we were able to successfully complete a large-scale adoption of social robots across 20 distinct elementary school classrooms and 292 3rd-5th grade students.

## KEYWORDS

Robot adoption, Robot tutoring, Child-robot interaction, Unsupervised deployment, long-term interaction

## 1 INTRODUCTION

Social robots are increasingly being marketed as tools to help promote academic achievement for students in schools due to their potential benefits for learners [3, 14]. However, to date, tutoring robots have not been adopted on a wide-scale by school systems. Little work has focused on the complex process of adoption of robot tutors into real-world classrooms by school systems. It is crucial to understand what factors impact the potential for this type of technology to be considered for wide-scale adoption in school systems. Without the wide-scale use of social robot tutors in real-world school classrooms, the potential for educational robots to positively impact student learning cannot be fully realized.

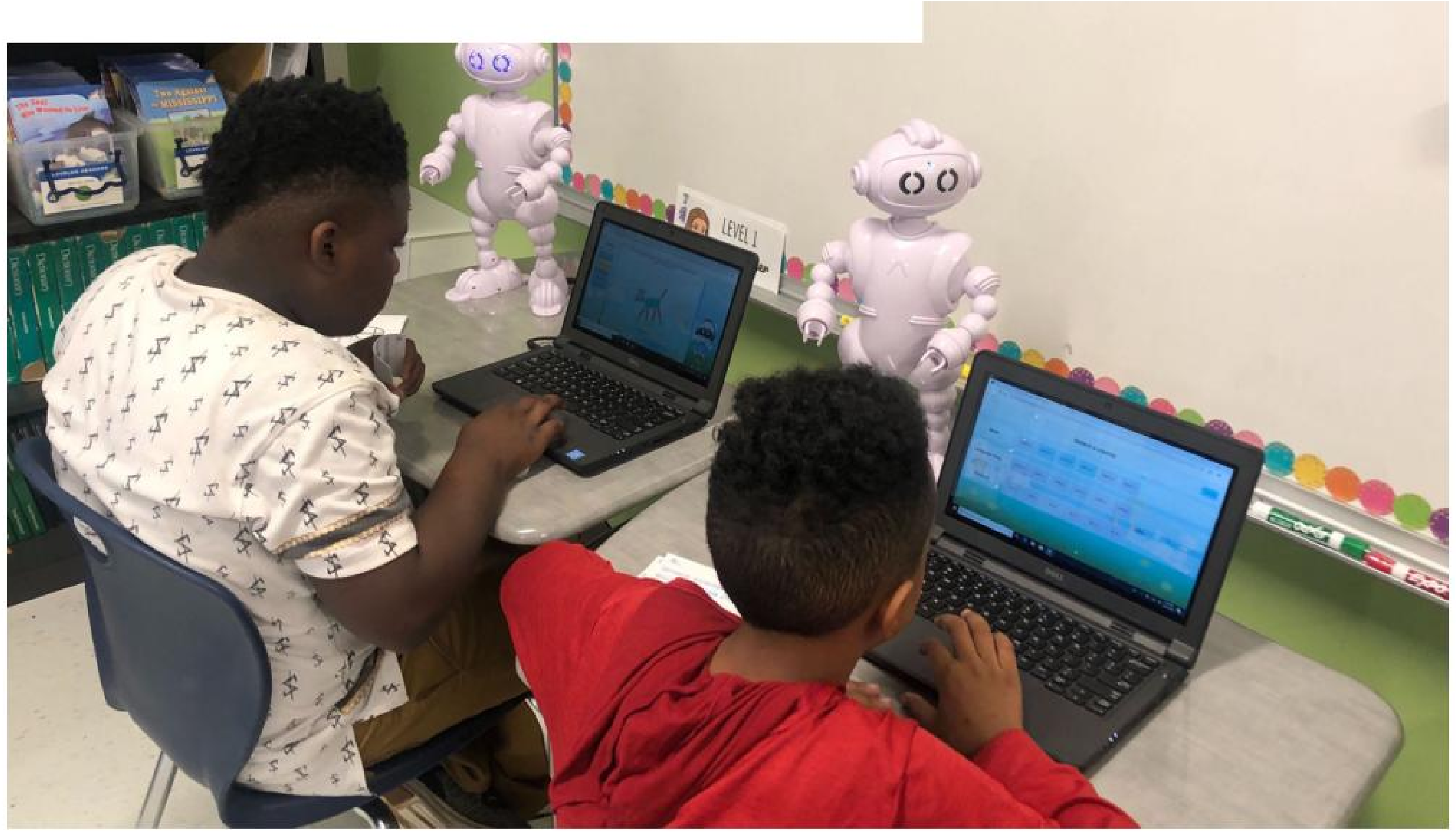

**Figure 1: Robots were adopted into classrooms as part of a large-scale unsupervised deployment of social robot tutors.**

The adoption of technology can be defined as a user's choice to acquire and use a new technology or innovation. With educational technology, successful adoption requires the consideration of a range of key stakeholders involved in the educational ecosystem, rather than individual users. The users that play a role in the adoption of educational technology typically include school administrators at the district level, principals, IT professionals, and teachers. In order to conduct a large-scale, multi-site deployment where robots would be used unsupervised in classrooms, acceptance and buy-in from a larger range of stakeholders is required. Successful adoption of robot tutors necessitates engaging with each of these different types of users and understanding the roles that each stakeholder plays.

Necessary conditions for technology adoption within the classroom typically include ease-of-use for teachers, some form of validated effectiveness, positive attitudes towards technology, and technology alignment with teacher goals [26]. Other prior deployments of educational technology offer guidance on conditions that foster adoption, such as adequate training, support, and involvement in planning for teachers [4]. Based on the recommendations outlined by prior educational technology adoption research, it is critical to deliberately design robot tutors and the deployment of robot tutors with these factors in mind.

In order to investigate both what it takes for school systems to adopt robot tutors in the classroom as well as how robots can be successfully broadly integrated in real-world classrooms, we designed a randomized control trial, conducted with a large-scale, unsupervised, deployment of robot tutors. In this paper, we define three phases of adoption of a robot tutoring system as: **Phase 1** - robots that were successfully *placed* in classrooms for unsupervised use; **Phase 2** - robots that were actively *integrated* into daily classroom activities during the execution of the study (Figure 1); and, **Phase 3** - robots that were in *continued use* in the long-term after the conclusion of the study. We begin by detailing the strategies we employed to foster adoption of the robot system by a diverse range of schools. We outline methods to facilitate placement, integration, and continued use. Next, we report on our findings during each of the three phases of the adoption process including outcomes from district and school placement, short-term usage and study protocol adherence across classroom sites, as well as plans for long-term use. We provide our observations on what factors were critical for successful adoption and detail the challenges faced in conducting a large-scale, in-the-wild deployment of social robot tutors.

# 2 BACKGROUND

In this section, we review relevant work on technology adoption, specifically as it relates to educational technology in the classroom. We also review prior work in robot tutoring and how robot tutors have been deployed in classrooms.

## 2.1 Technology Adoption

Technology adoption can be defined as a user's decision to use technology. According to early work in technology adoption, users fall into several different categories, such as innovators, early adopters, early majority, late majority, and laggards [21]. As these users engage with technology very differently from one another, it is important to understand what types of users are making the decision to acquire and utilize a certain type of technology. By understanding the attitudes of those ready to adopt novel technology, our planned deployment targets decision-makers in school systems who appear to be motivated, eager, and excited to use new technology and must be viewed as potential innovators or early adopters.

There are several models of technology adoption applied to educational technology settings that identify the factors necessary for adoption. One model identifies perceived usefulness, perceived ease-of-use, and attitudes towards technology as strong indicators of technology use [22]. Other paradigms focus specifically on treating teachers as goal-oriented decision-makers. Further, teachers must believe that they will have sufficient ability and resources to use the technology [26]. In order to have teachers successfully integrate new, innovative technology into their classrooms, we designed our robot tutoring systems and the deployment process itself with the core ideas of technology adoption in mind.

## 2.2 Educational Technology Deployments

Prior to social robot tutors, several other once novel technologies have become ubiquitous in school environments. Computers, digital learning software, and one-to-one learning devices like tablets are all examples of technologies that have been integrated within school systems [8, 27]. Several examples of large technology integration stress the importance of training and professional development for teachers who will use the technology in their classrooms [4, 5]. Other insights from prior research emphasizes that teachers' attitudes towards the technology as well as their self-efficacy beliefs are crucial factors in whether they accept and use the technology they are given [5, 8]. A common theme for fostering technology use by teachers in classrooms includes whether the technology focuses on student engagement [7]. Studies also outline the importance of having the various stakeholders buy-in to the importance of the technology in addition to having a shared vision for what the benefits of the technology are [7]. As the study we designed involves teachers utilizing robot tutors in their classrooms in an unsupervised manner, we used the recommendations from prior educational technology deployments to inform both the design of the deployment and the design of the robot tutoring system in a way that would facilitate use by teachers.

## 2.3 Educational Robots in Schools

A wide range of work in the HRI community has demonstrated that robot tutors are useful in promoting a variety of cognitive and affective outcomes for students [3, 11]. Studies in this domain have focused on demonstrating the benefits of physically embodied robots, personalized robot behavior, and longer-term interactions within educational settings [2, 9, 10, 13, 14, 16, 18, 19, 23, 24]. Though most of these studies involve smaller sample sizes, some have demonstrated effectiveness with a larger number of participants [25]. However, this technology still requires additional validation in the real-world settings it is designed for. One study evaluated the use of an unsupervised robot in classrooms and studied student usage over several months, where they provided observations about the students' perceived novelty of the robot and emphasized the need to have varied content for a longer-term deployment [6]. Our work details a deployment of robot tutors that spans multiple locations and classrooms and aims to investigate how social robot tutors are adopted by school systems and are subsequently used in an unsupervised context in the wild.

Given that user attitude towards technology is known to impact technology use in the classroom, perceptions of educational robots are a relevant consideration in a large-scale deployment of robot tutors in classrooms. Some work has considered acceptance of robots by users in schools including both students and teachers [1, 20]. In a study investigating the attitudes of teachers towards educational robots, they found that though teachers held some negative attitudes towards educational robots, they also saw robots as having potential to motivate their students [20]. Further, Kennedy et al. found that a primary concern from educational professionals about using robots in classrooms is that the robots would be distracting to the students [12]. Our work builds on prior findings of perceptions towards educational robots, by utilizing a robot tutoring system that mitigates negative perceptions of social robots and addresses pain points for teachers using the robots in their classrooms.

# 3 ROBOT TUTORING SYSTEM

In this section, we first describe the robot hardware and then outline the features of the robot tutoring system designed to promote educational technology adoption and complement classroom instruction to alleviate pain points for teachers. The robot used in the study deployment is an ABii robot. ABii is a small, tabletop robot that is approximately 16 inches in height and has 6 degrees of freedom (Figure 2). She is designed to interact one-on-one with students and facilitates tutoring interactions that help students practice math and reading skills. Students use a laptop or tablet to interact with the robot. During each robot-facilitated lesson, ABii records and adapts to attention and performance.

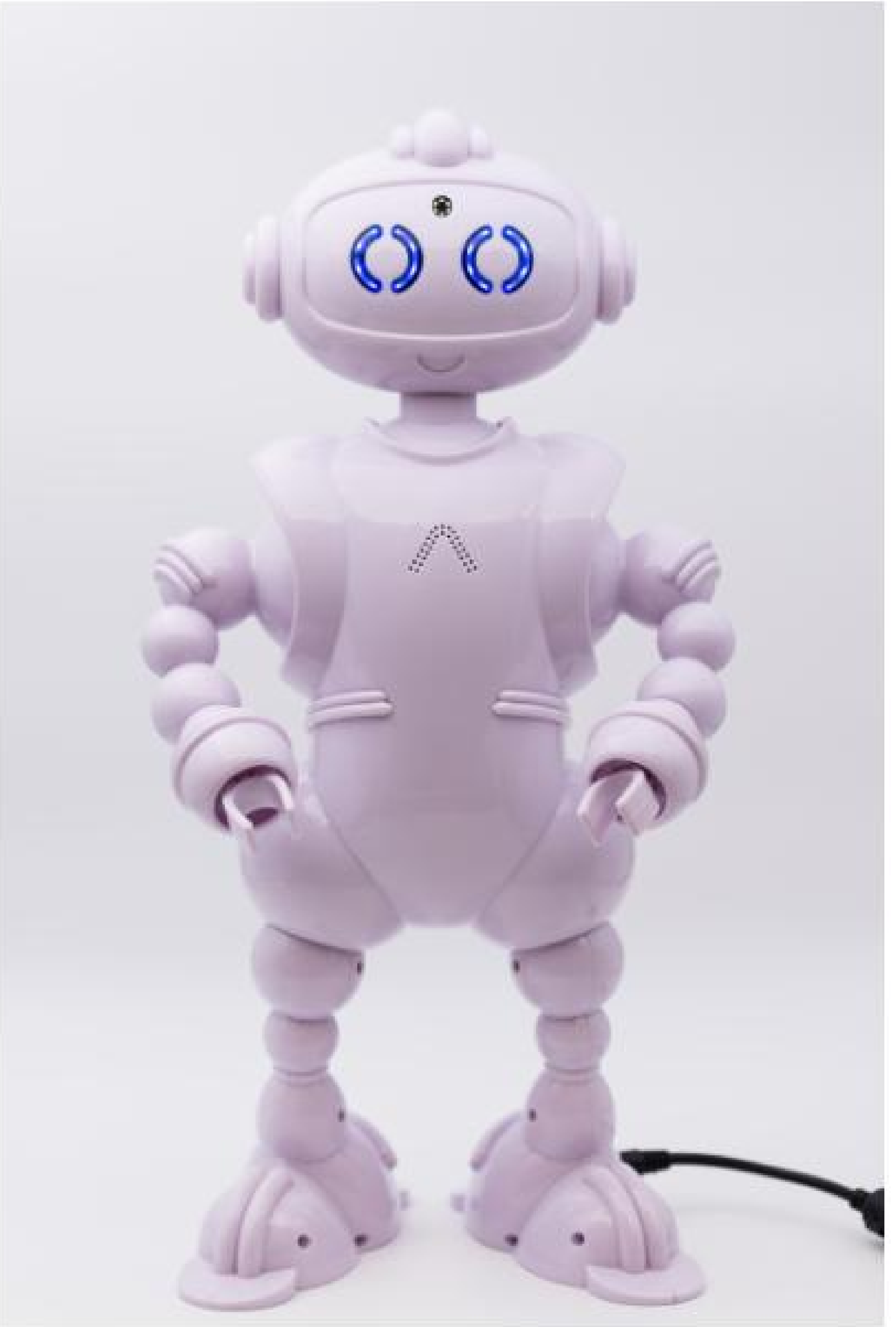

**Figure 2: ABii is a tutoring robot designed to interact one-on-one with students to help them practice core skills.**

Based on informal interviews, we learned that many teachers are looking for more time for individualized instruction during the school day. Further, teachers value engaging technology for their students and believe that the technology should complement classroom instruction in order to be effective. Therefore, we designed the ABii tutoring system to embody the following requirements:

**Engaging learning companion**— ABii has been deliberately designed as an engaging, personalized learning companion for students aged 5-10 years old. Building on years of HRI results involving tutoring robots, the robot's software delivers scaffolded tutorials that break down concepts in a stepwise manner. The robot delivers positive reinforcement and provides breaks during learning based on changes in performance and attention [17].

**Standards-aligned content**— Teachers also value technology that complements regular classroom instruction. To create useful content to match the class curriculum, we recruited certified teachers to create math lessons for the robot that are aligned with the national standards in math. Our conversations with both school administrators and teachers prior to the deployment indicated that this was an absolutely critical factor in influencing whether teachers would value having robot tutors in their classrooms and subsequently have students utilize them during the school day.

**Easy to setup and use**— ABii is designed to have a simple setup for teachers that allows them to create a user account, add students to their class on their dashboard, and launch lessons for the students. Because we designed the robot to be integrated into classrooms in an unsupervised manner, software was built to collect data during student use and remotely sync data to a server on the cloud at each reboot. ABii is also designed to be integrated into classroom time in a variety of different ways to mitigate the idea of distracting students during class time (described in Section 4.2.2).

**Reporting and feedback**— While the tutoring interactions with the robot take place between students and robots, ABii also generates reports for each student and compiles information about student performance and attention. These reports were created to provide feedback on which lessons students completed, what they answered correctly or incorrectly and how their attention may have influenced their score. Because teachers expressed the desire to receive data about student progress, we built ABii's software to automatically create reports after each student interaction on the robot to be viewed easily through a teacher dashboard.

# 4 METHODOLOGY: ADOPTION

Widespread adoption of robot tutoring technology in school systems requires adoption by several different levels of educational stakeholders. Due to this hierarchy, we propose a 3-phase approach to achieve large-scale adoption of robot tutors: Phase 1 - *placing* robots in school systems across multiple classroom sites; Phase 2 - *integrating* robot tutors into daily classroom activities in the short-term; and, Phase 3 - *continuing use* of robots in the long-term after the completion of the research study.

## 4.1 Phase 1: School Placement

In this section, we outline our strategy for engaging with different stakeholders in school systems to successfully place robot tutors in classroom sites. When deploying technology into a public school system we considered the nature of the hierarchical structure (Figure 3) and which strategies would be most effective for placing robots. We explored two fundamental approaches for placing robots in classrooms. In the top-down approach, district-level administrators, curriculum and technology directors were contacted at each school district and they, in turn, recruited school-level personnel to place robots in classrooms. In the bottom-up approach, school principals, instructional coaches and classroom teachers were initially engaged to directly place robots.

*4.1.1* ***Outreach***. In both top-down and bottom-up approaches, contact initiated by the researchers with the district or school-level stakeholder was conducted via email or phone call to share preliminary details about the study and to extend an invitation for an on-site demonstration of the robot system. In some cases, district and school-level personnel learned about the research study by word of mouth or through a community event where ABii was present. Upon expressing initial interest in participating in the study, the school or district was provided a demonstration of the robot tutor, a presentation of the study protocol and technical information required to connect the robot tutor to the school network. Once participation interest was confirmed, a follow up meeting was then scheduled with school staff to deliver the robots and to provide preliminary training to set up the robots.

*4.1.2* ***Placement***. District-level stakeholders that we engaged in the top-down approach included the superintendent, and members of the superintendent's team such as the curriculum and assessment coordinators, directors of instructional programs, special education and technology directors. In some cases a community-elected school board must approve large-scale initiatives, especially involving technology purchases. While district-level personnel typically make top-down decisions about the purchase and placement of technology, they also maintain the initial responsibility of internally communicating information about the research study and generating buy-in from school-level administrators and classroom teachers who will conduct the study. To aid this process, we provided the district-level point of contact with a folder of important study and robot information to be shared with school-level personnel.

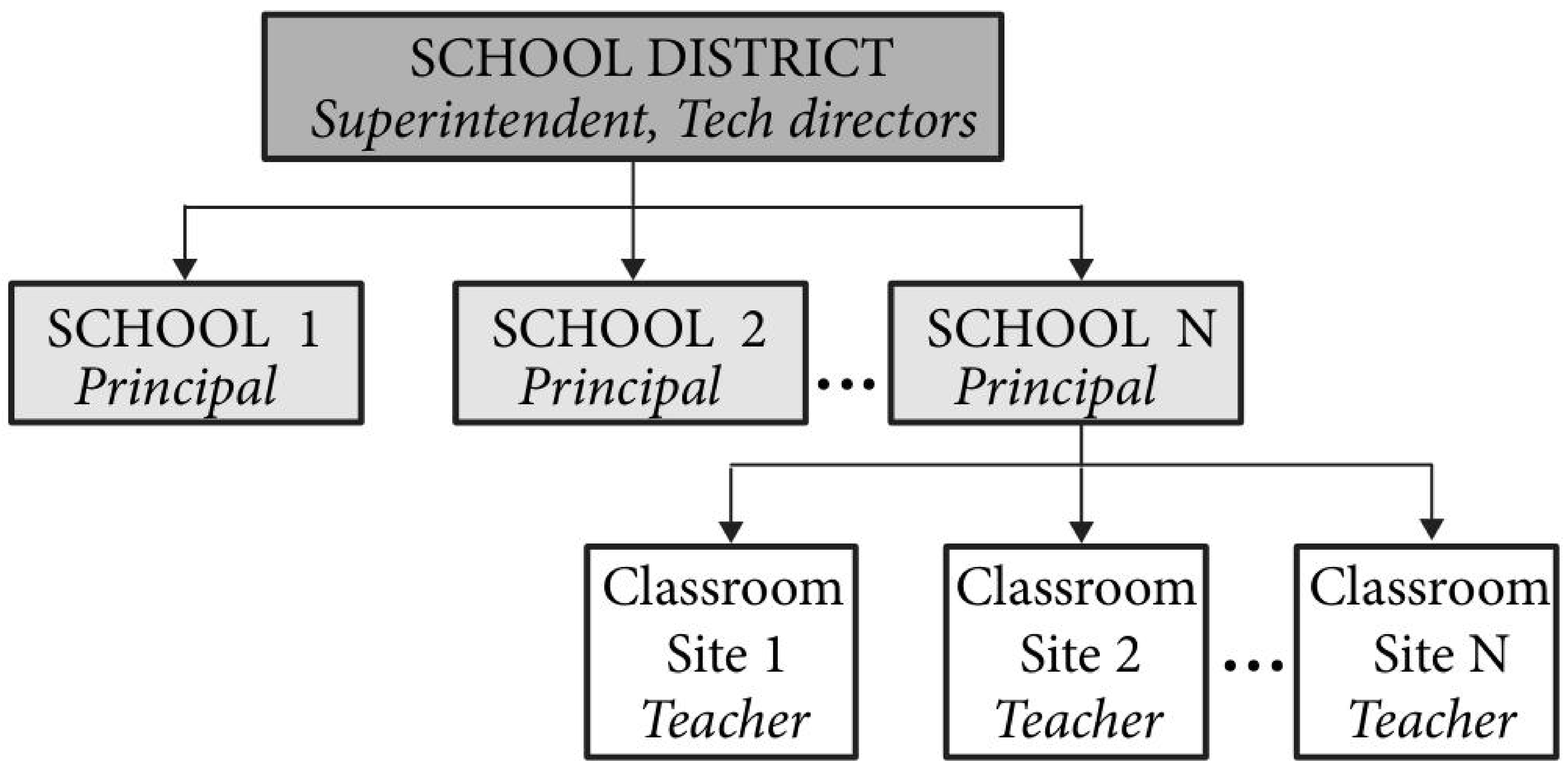

**Figure 3: Hierarchy of districts, schools, and classrooms. Each district corresponds to several schools, and each school contains several classroom sites.**

Conversely, stakeholders at the school level included principals, curriculum administrators, instructional coaches and classroom teachers. Although the timeline for robot placement was significantly streamlined at the school level, in order to garner critical support for robot placement from teachers, this bottom-up strategy included a more detailed, on-site demonstration and a greater effort from researchers to facilitate buy-in from teachers.

To support this study, we received a government-funded grant that provided funding for the placement of robots across schools and incentivized initial adoption. In exchange for their participation in the 8-week study, schools received 3-8 robots (based on the number of classrooms and teachers participating) at no cost to the organization. To further incentivize participation, school administrators also received access to the empirical data detailing the effectiveness of the robot for their students as well as on-site preliminary training to set up the robots.

*4.1.3* ***Training***. Once study participation was confirmed, key district or school-level stakeholders received technical specifications of the robot's capabilities and information pertaining to the websites the robot would need to access in order to transmit data using the school's network. In addition, preliminary training was scheduled for participating teachers and school-level administrators to assist teachers in setting up their accounts, enroll their students, and launch lessons.

## 4.2 Phase 2: Short-term Classroom Integration

The next phase of adoption deals with the integration and use of the robot tutors during daily classroom activities. To explore the short-term integration of the robots by teachers, we designed a study to promote short-term classroom integration and to measure the effectiveness of the robot in a real-world scenario. The study protocol was designed to be independently carried out by the teachers in a way that allowed them to integrate the robots into their everyday classroom activities. We measured short-term classroom integration through completion of the study, and adherence to the study protocol. Phase 2 begins after robot placement into classroom sites, and lasts for the duration of the study (8-weeks) described below.

*4.2.1* ***Study Protocol***. To investigate the effectiveness of using robots in real-world scenarios and to evaluate the level of classroom integration in an unsupervised deployment in the short-term, we designed a randomized control trial for teachers to conduct during a typical school day. Institutional Review Board approval was obtained on July 25, 2019 under study identification number Pro-45959. Completed and signed consent forms were required for teachers and parents and signed assent forms were required for participating students. Our target study population was 3rd-5th grade students from high poverty, low-performing schools as well as students from higher-performing schools. Our efforts were focused on recruiting at least 25% of the participants from low-income schools to ensure diversity of the study group.

Teachers randomly assigned students in 3rd, 4th, and 5th grade to two groups: (1) experimental and (2) control. Students in both groups completed pretests at the beginning of the study, midtests midway through, and posttests at the end of the study (8 weeks). These national standards-aligned math tests were also aligned with the grade level and subject matter covered in the lessons delivered by the robot tutor. During the first 4 weeks of the study, students in the experimental group received 2-3 sessions with the robot tutor each week, while students in the control group did not work with the robot tutor. During the following 4 weeks, students in the control group received 2-3 sessions with the robot tutor per week, while students in the experimental group did not interact with the robot tutor. Because the robots were integrated into daily classroom activities, while students in the experimental group utilized the robots, students in the control group participated in their regular classroom activities, which included a variety of paper and app-based practice activities.

At the end of the study period, completed tests were mailed back to the researchers for data analysis. Pre-, mid-, and posttest results were examined to compare learning gains realized with daily classroom instruction and activities alone versus classroom instruction augmented with robot-led learning activities.

*4.2.2* ***Use case***. In order for teachers to be able to implement the study protocol, we identified opportunities during the day when teachers could accommodate independent or small group learning time with a robot. We conducted informal interviews with early education teachers and administrators to uncover the operational aspects of how classroom instruction during a typical day and what the objectives were for each activity. Despite the variety of sites, several common classroom practices emerged as ideal opportunities for robot use during the school day.

**Coaching**— Many classroom teachers allot time during the day for individual math and reading coaching. During this time, students who require additional, one-on-one instruction to promote mastery in a particular subject, meet with an instructional “coach” who provides specialized intervention, tailored to the student's needs. Typically, these sessions occurred outside the classroom, with an educator trained in delivering intervention for a particular subject. The robot's lessons could be used to quickly identify comprehension gaps and report on recurring errors that may indicate a specific learning difficulty, while the instructional coach works with another student.

**Workshops**— Teachers indicated that whole-group teaching is often followed by independent learning time (ILT), where a small group of students work with the teacher and the remaining students work independently at their own desks to practice and reinforce the concept(s) covered during the whole-group time. Students working independently can use the robot during ILT in several ways. The robot can deliver a lesson in a scaffolded way to identify and report on problem areas in the stepwise comprehension of a problem. The robot can also provide an alternative explanation of the concept at a high level and a different illustration to promote comprehension. Further, the robot tutor can offer practice of the same or similar concept to reinforce the skill and provide an assessment of a student's overall proficiency in a particular topic.

**After school**— Teachers and administrators added that a robot tutor could be a valuable addition to their after-school instruction. High demand for individual tutoring, combined with the limited availability of certified teaching staff, creates a significant opportunity for robot tutors to be used in after-school programs as well.

*4.2.3* ***Lesson Design***. Although the time allotted for each of these activities varies, they typically give students the opportunity to work with a robot tutor for 15 to 45 minutes at a time. This provides a definitive limitation on the ideal length for each robot lesson and serves as a guiding benchmark for the lessons created for this study. We determined that the robot's lessons should be no longer than 15 minutes to accommodate this time frame.

*4.2.4* ***Support***. Once robots were placed in each classroom, participating teachers received regular weekly emails to provide guidance on tasks to be completed that week and answer any questions they may have. Phone and email support was also offered to teachers to assist in the adherence to the study protocol procedures. Reminders were sent to ensure that: (a) all consent and assent forms were distributed and returned, (b) students were randomly assigned to the experimental and control groups, (c) students received pre-, mid- and posttests at the appropriate times during the study period, (d) students were receiving 2-3 sessions per week with the robot, (e) robots were periodically synced to upload student data and download any new software and, (f) study materials were shipped back to the researchers at the conclusion of the study.

## 4.3 Phase 3: Long-term Continued Use

After describing the short-term adoption of robot tutors through the execution of the study protocol in Phase 2, we consider long-term adoption through continued use of the robots in Phase 3. To foster long-term adoption of the robots, we designed recommendations and training for classroom sites based on data collected during Phase 1. Factors influencing recommendations included the organization's existing level of technology integration in the classroom, class size and overall student proficiency scores. Finally, three levels of training were designed to accommodate the diverse needs of participating schools.

*4.3.1* ***School Readiness and Student Need***. The existing level of classroom technology integration was evaluated according to the SAMR Model (Substitution, Augmentation, Modification and Redefinition) [15]. The SAMR Model defines four levels of technology integration whereby technology is implemented to complement, extend and redefine classroom instruction to achieve greater effectiveness. We also considered whether the school had implemented a 1-to-1, device-to-student initiative, for grades 3-5 classrooms. For schools at the earlier stages of technology integration, additional teacher training was recommended to promote an understanding of how to integrate the robots into regular classroom activities and how to leverage robot data reports improve student progress. For schools at the latter stages of technology integration, teacher training was recommended to provide information on incorporating the robot as part of higher-level or project-based learning strategies.

The average number of students per classroom and overall math proficiency rate also informed continued use recommendations for each school. To ensure that students received the optimal number of sessions per week, classes with at least half of the students testing below proficient in math were recommended a 1-to-8 robot-to-student ratio, whereas classes with less than half of the students performing below proficient were recommended a ratio of 1-to-10 robots per student.

*4.3.2* ***Training***. While all schools received preliminary training to set up the robots for use during the study, three additional levels of training were designed to support the diverse needs of participating schools: *Level 1*— Integrate the Robot Tutor with Curriculum; *Level 2*— Leverage Data to Improve Student Performance; *Level 3*— Creating Robot Lessons for Project-Based Learning.

# 5 RESULTS

In this section, we evaluate our strategy for the adoption of robot tutors by schools. We define successful adoption in each of the three phases. Phase 1 adoption is measured as robots successfully placed into classroom sites. Phase 2 adoption is measured by short-term integration into daily classroom activities through study completion and adherence to the study protocol. Phase 3 adoption is measured by organization-level commitment to continued use of the robots after completion of the study.

## 5.1 Phase 1: School Placement Results

**Outreach**— Using our top-down and bottom-up outreach approach, we contacted 64 stakeholders at both the school and district levels. The contacts included superintendents and technology directors at the district level, and principals, coordinators, and teachers at the school level. Of these 64 stakeholders, 47 did not respond to the initial contact. Fourteen contacts either at the school level or district level agreed to an on-site demonstration of the robot, subsequently enrolled in the study and placed the robot tutors in their classrooms. An additional 4 organizations enrolled in the study and adopted robots after hearing about the robot tutors through other schools and 2 more organizations learned about the robot through community events and contacted us to participate in the study. The bottom-up approach proved to be a faster method for placing robots in classroom sites and garnered more immediate teacher buy-in, but required more coordination from the research team to facilitate the technical integration of the robot with school networks, which relied on district-level resources. Robot placement coordinated by district-level stakeholders via the top-down approach typically required more time to confirm, but streamlined the technical set up of robots on school networks and required less researcher effort to coordinate deployment across individual schools.

**Table 1: In Phase 1 of the deployment, we placed 129 robots in 74 classroom sites across 30 different school-level locations.**

| Org. # | 1 | 2 | 3 | 4 | | | | | | 5 | 6 | 7 | | 8 | | | 9 | 10 | 11 | 12 | 13 | 14 | | | 15 | 16 | 17 | 18 | 19 | 20 | |
|---|---|---|---|---|---|---|---|---|---|---|---|---|---|---|---|---|---|---|---|---|---|---|---|---|---|---|---|---|---|---|---|
| School # | 1 | 2 | 3 | 4 | 5 | 6 | 7 | 8 | 9 | 10 | 11 | 12 | 13 | 14 | 15 | 16 | 17 | 18 | 19 | 20 | 21 | 22 | 23 | 24 | 25 | 26 | 27 | 28 | 29 | 30 | Total |
| District-Level | ✓ | ✓ | | ✓ | ✓ | ✓ | ✓ | ✓ | ✓ | ✓ | ✓ | ✓ | ✓ | ✓ | ✓ | ✓ | | ✓ | | | | ✓ | ✓ | ✓ | | | | | ✓ | | 20 |
| School-Level | | | ✓ | | | | | | | | | | | | | | ✓ | | ✓ | ✓ | ✓ | | | | ✓ | ✓ | ✓ | ✓ | | ✓ | 10 |
| # Classroom Sites | 3 | 3 | 1 | 1 | 1 | 2 | 1 | 1 | 1 | 3 | 3 | 5 | 2 | 1 | 1 | 1 | 3 | 3 | 6 | 5 | 4 | 2 | 2 | 2 | 4 | 4 | 1 | 2 | 3 | 3 | 74 |
| # Robots | 6 | 6 | 3 | 2 | 2 | 4 | 2 | 2 | 2 | 6 | 6 | 5 | 4 | 2 | 2 | 2 | 6 | 6 | 6 | 8 | 6 | 2 | 2 | 2 | 8 | 5 | 5 | 3 | 6 | 8 | 129 |

**Placement**— We successfully placed robots at 20 different organizations. These 20 organizations consisted of 30 different school-level locations and 74 distinct classroom sites (Table 1). In total, 129 robots were adopted during Phase 1 of the deployment and placed into classroom sites. Of these 20 organizations, 10 involved contacts made at the district level and 10 were made at the school level. Our primary strategy for placing robots was top-down and involved direct contact of stakeholders at the district level of public schools.

## 5.2 Phase 2: Short-Term Integration Results

After placing 129 robots across 74 classroom sites during Phase 1 of our deployment, Phase 2 focused on the short-term integration of robot tutors into daily classroom activities, as measured by the completion of the study protocol described in Section 4.2.1. Due to COVID-19 and the premature closing of schools during the 2019-20 school year, the majority of sites which enrolled in the study were not able to complete the full 8-week protocol and a decision was made to continue the study in the 2020-21 school year. For the purposes of this paper, we focus our analyses on robot adoption across classroom sites during the first four weeks of the study. We evaluate which classroom sites placed and then successfully integrated the robots into their daily classroom activities by measuring their adherence to the study protocol. We also report on how many students adhered to the study protocol. This includes completing the pretest and the midtest for both groups, and 4 weeks of regular robot usage for the experimental group.

**Use Case Results**— Despite the various use cases described here, all participating organizations were provided the same study protocol. One organization used their robots during math coaching time to augment the efforts of an instructional coach working with a small group of students. While the math coach worked one-on-one with a student, the remaining students received additional practice with the robot tutor. Once the students completed the prescribed lesson(s) with the robot, their stepwise performance could be quickly reviewed to identify comprehension gaps, thereby making the coach's one-on-one time with the student more efficient.

Alternatively, 2 organizations implemented the robots during an after school program to provide additional instructional support to students. In this use case, after school staff implemented a number of robots in a single room to work with a group of students. In both organizations, sessions with the robot were provided to students during homework assistance or study time.

The majority of participating organizations, however, implemented the robots during their regular math workshop time in their classrooms to vary the type of independent math practice students received. One or two robots were set up around the perimeter of the classroom and students were sent, one to each robot, to work with the robot while the remainder of the class worked on practicing the same skills using printed worksheets or an online math application. During a typical math workshop session, 2 or 3 groups of students completed sessions with the robot tutor(s).

**Study Completion**— Of the 74 classroom sites in which the robots were placed, 20 sites were able to fully complete the study within the 2019-20 school year and an additional 38 sites are planning to complete the study in the 2020-21 school year. Due to district-wide decisions to offer virtual learning in lieu of in-class instruction, three sites were not able to complete the study in the 2019-20 school year and will not be completing the study in the 2020-21 school year. Three additional sites will not be completing the study due to changes in school leadership, and the remaining 10 sites have not yet made a decision about participating in the 2020-21 school year. Based on the number of paper test scores for classroom sites that completed the study and the consent forms reported by teachers for sites that did not complete the study, approximately 1,176 students were enrolled across the 74 classroom sites. Of this total, 292 students were able to fully complete the study in the 2019-20 school year, and an additional 523 students are expected to complete the study in the 2020-21 school year.

**Protocol Adherence**— Adherence to the study protocol was not uniform across classroom sites. Consequently, we defined protocol adherence as the number of students who completed required assessments and who engaged in the number of prescribed sessions with the robot. Complete adherence to the study protocol required pretest and midtest completion, as well as at least 6 sessions with the robot tutor for the experimental group. Partial adherence required pretest and midtest completion and at least 1 session with the robot tutor. No adherence was defined as either not having completed at least one of the tests or having no record of robot sessions. Protocol adherence was analyzed across the 292 students who completed the study. Of these, 76 students did not adhere to the protocol due to missing pretest or midtest scores, or lack of data for robot sessions for the experimental group. An additional 38 students were considered partially adherent as they took fewer than 6 robot lessons but completed the pretest and the midtest. The remaining 178 students across both groups exhibited full adherence to the study protocol, showing that approximately 61% of participants who completed the study were able to adhere to the study protocol as defined, without supervision by the research team.

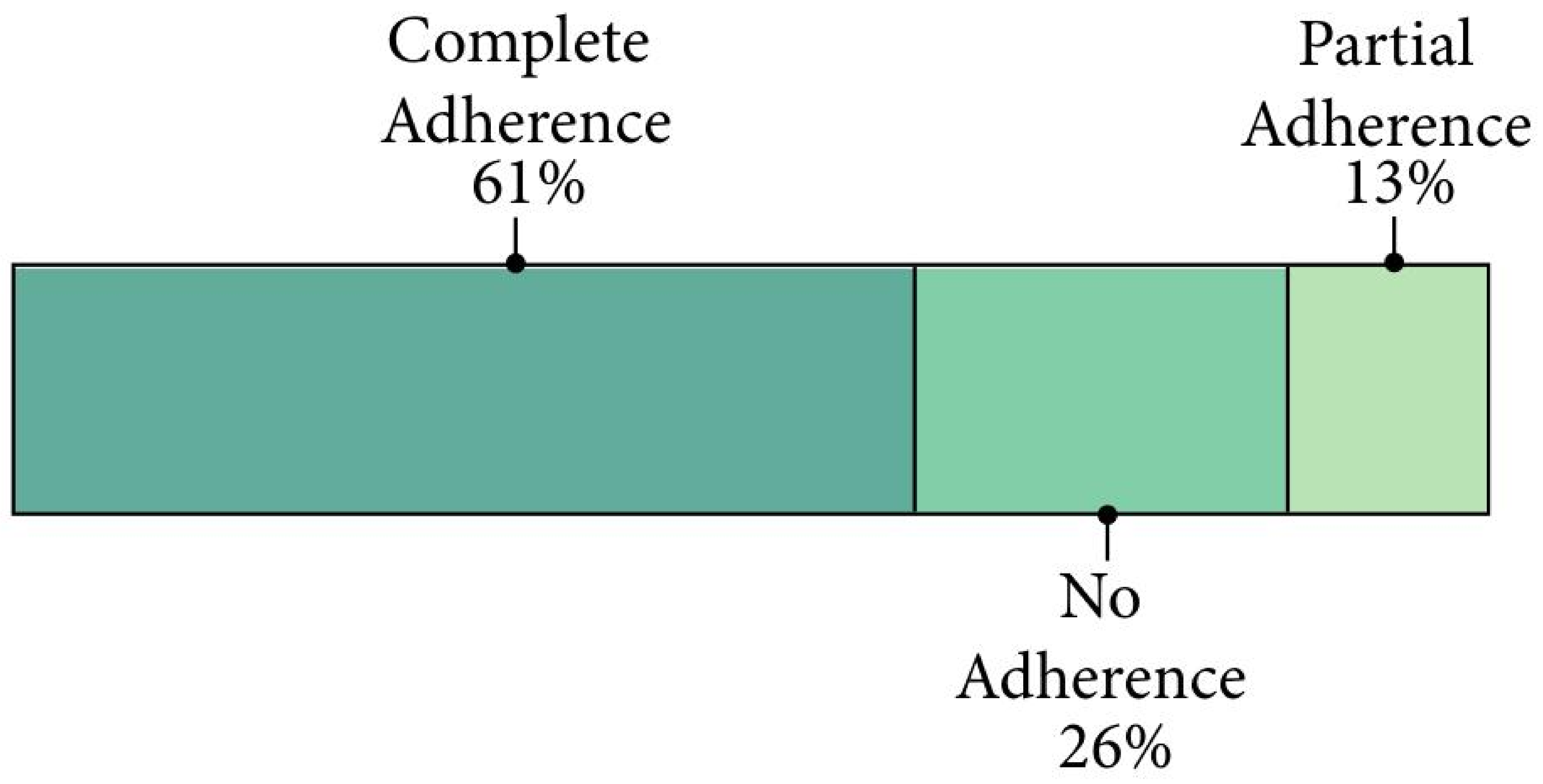

**Figure 4: Proportion of the 292 students who completed the study that exhibited complete adherence, partial adherence, and no adherence to the study protocol.**

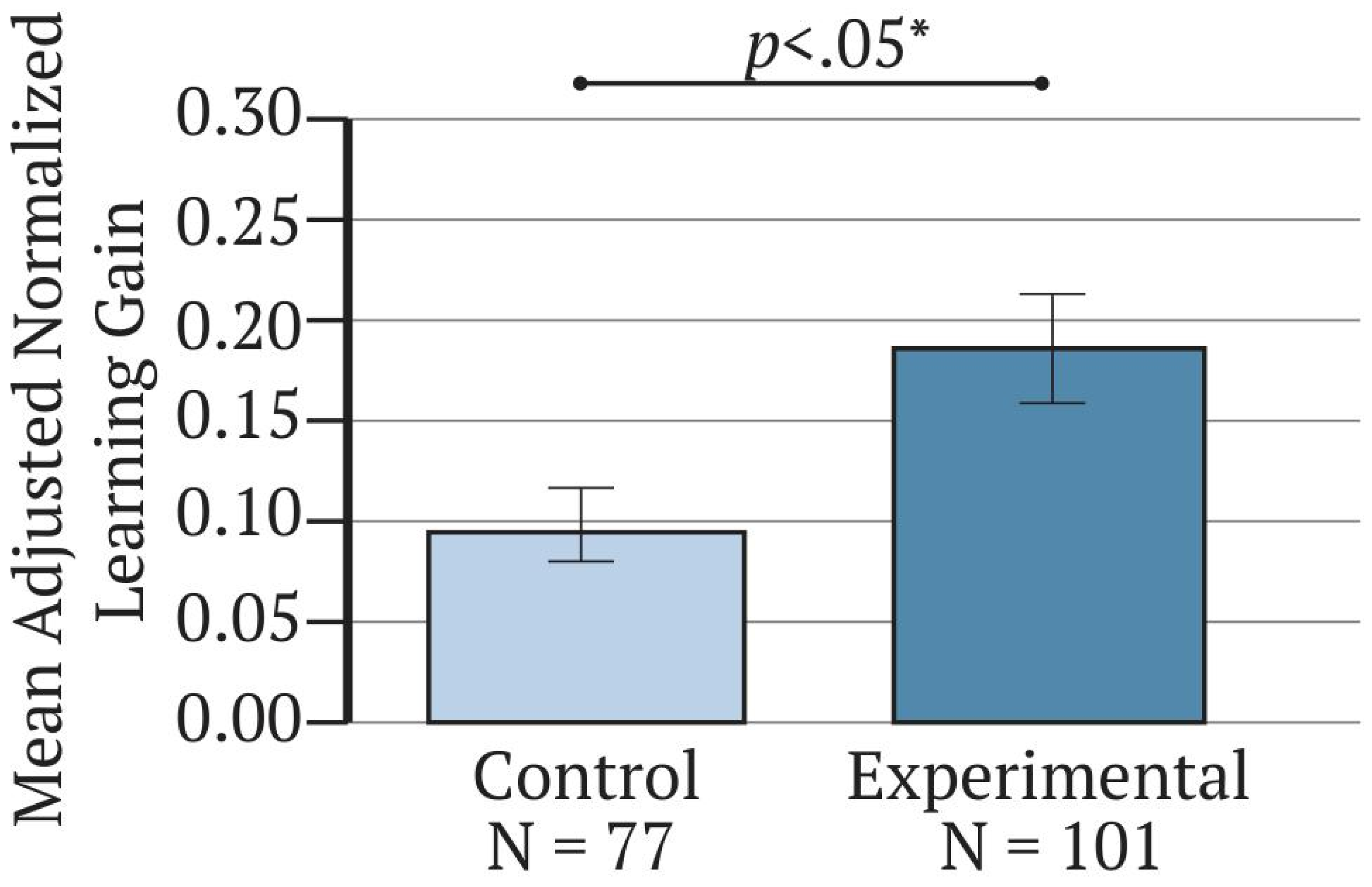

**Figure 5: Results show the benefits of integrating robot tutors into daily classroom activities on math comprehension: students in the experimental group improved their scores significantly more than those in the control group as measured by learning gains. Error bars represent standard error.**

**Effectiveness**— We conducted preliminary analyses to understand the effectiveness of the robot tutors for promoting math comprehension. We used learning gains as an objective measure to evaluate how robot interaction over a 4-week period impacts scores on a standardized math test. Adjusted normalized learning gain (*anlg*) is defined as the normalized difference between pre- and midtest scores for each student, where negative differences are defined as 0. Both the pre- and midtest scores are represented as accuracy values calculated by dividing the number of questions answered correctly by the total number of questions on the test.

Of the 178 students who exhibited complete protocol adherence, 77 were in the control group and 101 were in the experimental group. We use an independent samples t-test to understand differences in *anlg* between groups. Our results indicate that participants in the experimental group ($M = .17, SD = .25$), showed statistically significant improvements in pretest to midtest scores compared to the control group ($M = .095, SD = .17$), $t(176) = 2.392$, $p = .018$. This result demonstrates that students who interacted with a robot tutor as part of their regular classroom activities realized learning gains that were significantly greater than those in the control group who received other types of math practice. Although this work primarily focuses on the strategies for successful adoption, complete empirical results from the ongoing user study will be published upon the conclusion of the study.

## 5.3 Phase 3: Long-Term Continued Use Results

We initially planned to study long-term use of the robots by measuring continued use across classroom sites after the study protocol was completed. Due to COVID-19, the majority of enrolled school organizations closed before they could complete the study. Nonetheless, at least 80% of originally enrolled organizations have either completed the study or have committed to completing the study during the 2020-21 school year, indicating a strong commitment to continue using the robots as well as completing the research study protocol. Further, several organizations that completed the original study protocol have purchased more robot tutors to make them available to additional schools under their purview. We contacted each of the 20 organizations to determine whether they planned to either complete the study or continue using the robots, based on whether their classroom sites completed the study before school closures. Below are the categories that the organizations fall into based on status of study completion and confirmed commitment to continued use. We evaluate this at the organization level because each organization's point of contact is the decision-maker for all the robots placed within their organization's classroom sites.

**Completion and Continuation** We divided organizations into the following categories: *completed, continuing* – organizations with classroom sites that both completed the study and provided confirmation that they are continuing to use the robots with students (4 organizations, 20%); *not completed, continuing* – organizations with classroom sites that could not complete the study in the 2019-2020 school year and have committed to continuing the research study in the following school year (9 organizations, 45%); *completed, not confirmed* – organizations that were able to complete the study and may be planning to continue use of their robots, but have not confirmed this commitment (3 organizations, 15%); *not completed, not confirmed* – organizations that were not able to complete the study during this school year that may be planning to continue using their robots, but have not provided final confirmation of this commitment (2 organizations, 10%); and *not completed, not continuing* – organizations that did not complete the study and will not be using their robots in the future (2 organizations, 10%). A summary of the organizations that have committed to continued use can be seen in Figure 6. With 13 of the 20 organizations committing to continued use, we have confirmation that 65% of the robots we successfully placed will continue to be used across classroom sites.

**Purchase of Additional Robot Tutors and Training.** Of the 7 organizations that completed the study, 3 purchased additional robots to place in one or more of their schools. Two of these 3 organizations placed the robots in their 3rd-5th grade classrooms and 1 organization placed the new robots in their after school program. Two of the 3 organizations who purchased the robots, placed them in their low-income, low performing schools. Further, organizations that purchased additional robots for their classrooms also purchased professional development to provide necessary training for their teaching staff.

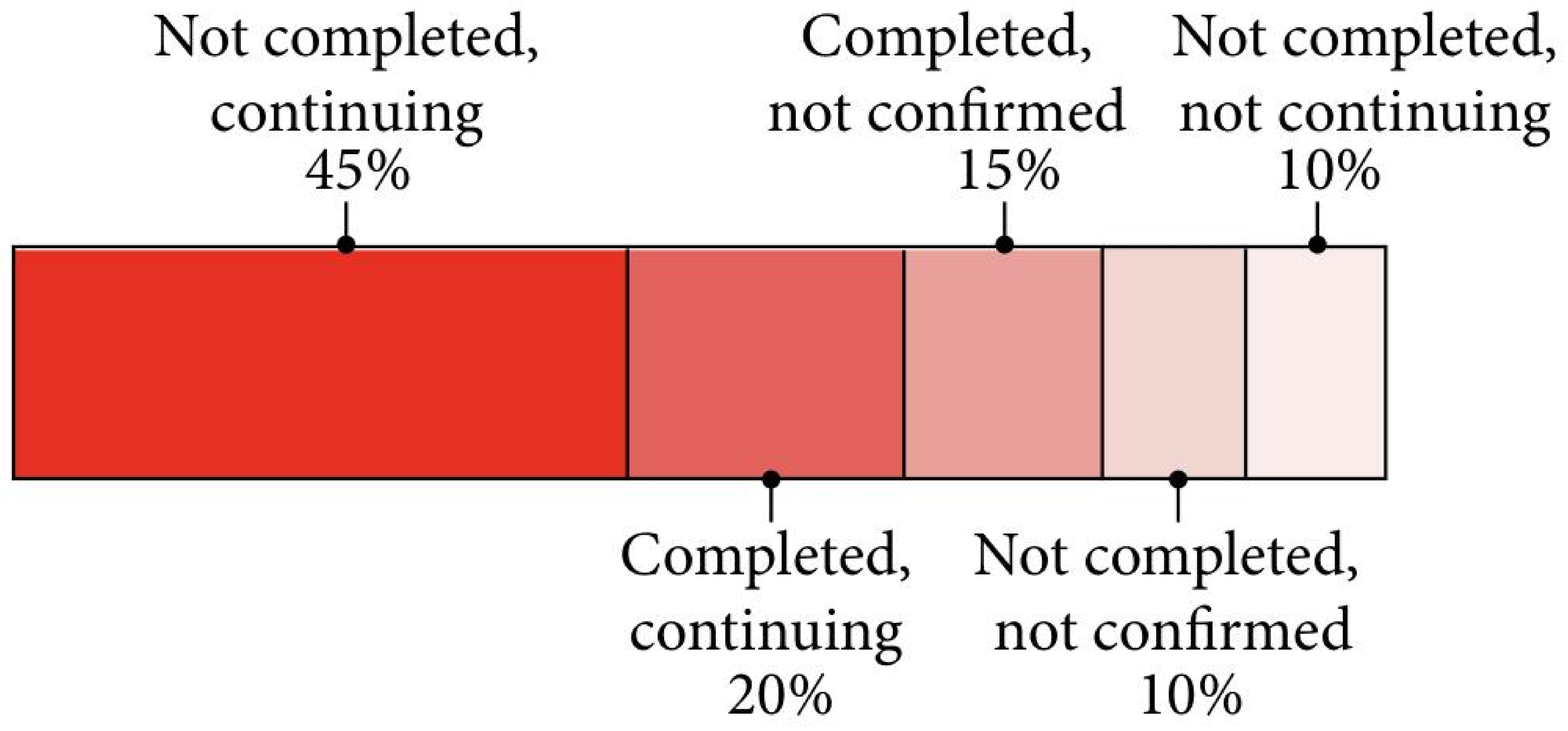

**Figure 6: Proportion of the 20 organizations that placed robots in classroom sites during Phase 1 grouped by study completion status and commitment to continued use.**

## 6 DISCUSSION

**School Placement.** There is no single path for successful adoption of robot tutors by schools. However, whether a top-down or bottom-up approach is used, inviting all affected school stakeholders to participate in the initial set up and training is critical to adoption. School stakeholders who are affected by the introduction of new robots include the informational technology staff, district and school administrators, instructional or curriculum coaches and teachers. Additionally, when we observed some early reluctance to adopting the robots from the teaching community, we found several efforts to be most effective for addressing their concerns. We increased our efforts to communicate the ways in which the robots can support teachers, we invited members of the teaching community to engage in the development of the lesson content, and we encouraged early teacher adopters to publicly share their experiences with their peers. Further, to help develop an ecosystem of educators, we established a consistent communication channel to share ongoing feedback from teachers using robots.

**Short-Term Classroom Integration.** Several factors contributed to each teacher’s ability to successfully integrate the robots into their regular classroom activities. Our deployment strategy was carefully scheduled around school closings for holidays, teacher and student availability and existing technical support at the site. However, there were factors influencing successful integration that we could not control for, including variances in teacher workload, instructional and classroom management strategy, and intrinsic teacher motivation to use the robot tutor as part of independent instructional time. Each of these variables impacted adherence to the study protocol and consequently, affected the number of completed tests, the number of student sessions with the robot, and the resulting improvement in performance for those students. It is imperative that researchers continue to perform user experience studies to inform how and when robots will be effectively integrated into the classroom for long-term use. To that end, recognizing the existing school and classroom infrastructure to find opportunities for supporting the integration of robot tutors is key.

There are significant variances in instructional and classroom management, attitudes toward technology and facility with technology integration and it is therefore crucial to provide various types of teacher training to facilitate the effective integration of the robot tutors within daily classroom activities.

**Long-Term Continued Use.** We deployed robots into organizations that ranged widely in size, proficiency scores, and average income level. Irrespective of size or income demographics, we found that organizations with district-level leadership who possessed a strong commitment to advancing academic achievement through technology were most likely to provide the support necessary for long-term adoption across multiple sites. We also observed a number of school-led initiatives which positively reflected a commitment to long-term robot integration.

Teachers in several classrooms also leveraged the robot tutor as a reward to incentivize students to complete a task or to promote good behavior. Teachers granted robot "tickets” each worth 5-10 minutes that students could redeem during free time. In another example, schools decided to move the robot tutors from one location to another to find the best fit for their students and maximize the robot’s impact. In one school district adoption, robots were initially placed across multiple schools for the research study. However, when they completed the study and purchased additional robot tutors, the district leadership decided to concentrate them all in a single elementary school with low math proficiency scores. In another school, robot tutors that were originally used in the classroom were moved to the math coaching room to better accommodate the needs of students receiving intervention.

## 7 CONCLUSION

Our work is the first to present a cohesive approach for a large-scale deployment of robot tutors in classrooms across multiple school locations. We detailed our strategy at each of the three phases of adoption–placement, short-term classroom integration, and long-term continued use. In Phase 1, the outreach strategy we employed led to the successful placement of robot tutors across many school systems. In Phase 2, we observed that with the right training, support, and usage guidance, teachers were able to integrate robot tutors into their daily classroom activities. Despite difficulties encountered due to COVID-19 upending normal classroom instruction, in Phase 3, we found that the majority of our placed robot tutors will be in continued use after the short-term. We conclude that our 3-Phase approach designed to foster large-scale adoption of robot tutors in classrooms can be used to conduct long-term deployments of robot tutors and successfully integrate robot tutors into classroom settings.

## 8 DISCLOSURE

The authors of this paper are employed by and have an equity stake in the company that commercially manufactures and markets the robot tutor featured in this research. The authors may financially benefit from this interest, if the company is successful in marketing products related to this research. The terms of this arrangement have been reviewed and approved by the company in accordance with its policy on objectivity in research.